\documentclass[%
 reprint,
 amsmath,amssymb,
 aps,
prc,
nolongbibliography
]{revtex4-2}

\usepackage{graphicx}
\usepackage{dcolumn}
\usepackage{bm}
\usepackage{xcolor}

\newcommand{\unitn}{\mathrm{fm}^{-3}}
\newcommand{\unitk}{\mathrm{fm}^{-1}}
\newcommand{\mev}{\mathrm{MeV}}
\newcommand{\kf}{k_{\mathrm F}}

\begin{document}

\title{Proton polaron in neutron matter at finite temperature from \\ chiral two- and three-body forces}
\author{David Friedenberg}%
\email{dfriede1@tamu.edu}%
\affiliation{Cyclotron Institute, Texas A\&M University, College Station, TX 77843, USA}%
\affiliation{Department of Physics and Astronomy, Texas A\&M University, College Station, TX 77843, USA}
\author{Jeremy W. Holt}%
\email{holt@physics.tamu.edu}%
\affiliation{Cyclotron Institute, Texas A\&M University, College Station, TX 77843, USA}%
\affiliation{Department of Physics and Astronomy, Texas A\&M University, College Station, TX 77843, USA}

\author{Yeunhwan Lim} \email{ylim@yonsei.ac.kr} \affiliation{Department of
Physics, Yonsei University, Seoul 03722, South Korea}


\begin{abstract}
We investigate the quasiparticle and spectral properties of a single proton impurity in homogeneous neutron matter at finite temperature using two- and three-nucleon interactions derived from chiral effective field theory. The complex-valued proton self-energy is calculated self-consistently up to second order in many-body perturbation theory at densities $n = 0.02\,\text{--}\,0.32\,\unitn$ and temperatures up to $T = 25$\,MeV. With two-nucleon forces alone, the zero-temperature proton polaron energy decreases monotonically with density. The inclusion of three-nucleon forces produces a minimum near $n=0.24\,\unitn$ and shifts the polaron energy upward by about 75\,MeV at twice saturation density. At supranuclear densities, we find that three-nucleon forces also enhance the low-momentum proton effective mass significantly above its free-space value. This enhancement originates from the strong energy dependence of the proton self-energy and is rapidly suppressed with increasing temperature. The proton spectral function broadens considerably with increasing neutron density, while thermal broadening is most pronounced at low proton momenta. Finally, we estimate the density-dependent nuclear symmetry energy from the proton polaron energy and neutron chemical potential. Despite the strong sensitivity of the polaron energy to three-nucleon forces, the resulting symmetry energy is relatively insensitive to their inclusion and agrees well with existing nuclear experimental and astrophysical constraints.

\end{abstract}

\maketitle
\raggedbottom


\section{\label{sec:introduction}Introduction}

Understanding the behavior of a mobile impurity (a ``polaron'') immersed in a degenerate medium has emerged as a unifying theme across many areas of physics. Early theoretical work focused on electrons dressed by lattice distortions in an ionic crystal \cite{landau33,frohlich54,feynman55,prokofev98}, and more recently, the problem has received attention in the context of ultracold atomic gases \cite{chevy,combescot07,prokofev08,prokofev08bold,punk09}. Properties of fermion polarons, including the polaron energy, effective mass, and quasiparticle residue, have been investigated experimentally \cite{schirotzek,nascimbene09,navon10,kohstall} and compared with predictions from many-body theory. Polaron physics also arises in magnetic systems \cite{koepsell}, Bose--Einstein condensates \cite{jorgensen16,hu16}, and two-dimensional semiconductors \cite{sidler,efimkin17}. For comprehensive reviews, see Refs.~\cite{massignan,scazza22,massignan_rmp}.

The extreme neutron-proton asymmetry in neutron stars motivates a similar description of protons as mobile impurities embedded in a dense neutron Fermi sea. Other baryonic impurities of particular interest in neutron stars include hyperons, such as the $\Lambda$, $\Sigma^-$, and $\Xi^-$, whose single-particle properties are central to the neutron star ``hyperon puzzle'', where hyperons are naively expected to appear in the cores of the most massive neutron stars based on theoretical and experimental investigations of hyperon-nucleon interactions, yet their appearance would generically soften the equation of state and lower the neutron star maximum mass below the masses of the heaviest observed pulsars \cite{demorest,antoniadis,cromartie,fonseca21}. The hyperon puzzle and proposed resolutions have been reviewed in Refs.~\cite{chatterjee16,bombaci17,vidana18,tolos20,burgio21}, and the underlying hyperon-nucleon interactions and hypernuclear data are reviewed in Refs.~\cite{gal16,petschauer20}. Brueckner-Hartree-Fock and chiral effective field theory calculations indicate that the in-medium $\Lambda$ single-particle potential, and hence the hyperon threshold density, is particularly sensitive to hyperon-nucleon-nucleon three-body forces \cite{baldo,vidana11,haidenbauer,petschauer,kohno,gerstung}. Ab initio calculations likewise find that a repulsive $\Lambda NN$ force can shift the onset of $\Lambda$ hyperons in neutron matter above the densities reached in neutron stars \cite{lonardoni,tong}. 
Given the uncertainties in present modeling of $\Lambda NN$ forces, the important role of three-body forces in determining impurity properties can be investigated with greater theoretical control in the proton polaron sector, which may then provide insight into the corresponding, less well-constrained hyperon polarons.

Beyond determining the equilibrium composition of neutron star matter, the microscopic properties of baryonic impurities, including their effective masses, lifetimes, and spectral functions, have important implications for the thermal evolution, transport properties, and dynamics of neutron stars. In particular, quasiparticle effective masses and spectral functions influence the phase space available for neutrino emission and absorption \cite{yakovlev01,reddy,alford}, while quasiparticle energies and residues affect nucleon pairing gaps and superfluid properties \cite{dean03,lombardo,sedrakian19}. Quasiparticle scattering rates and effective masses similarly govern the neutron star thermal conductivity and shear viscosity \cite{shternin}.


\begin{figure}[t]
\includegraphics[width=\columnwidth]{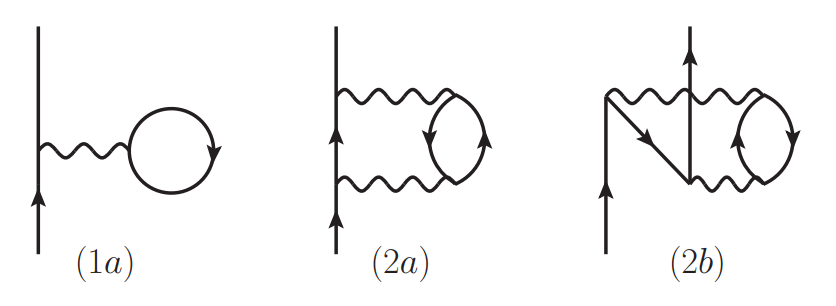}
\caption{First- and second-order self-energy diagrams for the proton polaron problem. Wavy lines denote interaction vertices in the diagrammatic convention of Refs.~\cite{holt13,holt16}. The impurity limit retains the first-order particle term (1a) and the particle scattering term (2a).}
\label{fig:diagrams}
\end{figure}

The study of polarons in nuclear matter has a long history, with early investigations by Kutschera and W\'ojcik \cite{kw} exploring the coupling of a proton impurity to density fluctuations in neutron matter and predicting a substantial enhancement of the proton effective mass and possible localization at high densities \cite{loc}. More recently, quantum Monte Carlo and Brueckner-Hartree-Fock calculations of neutron impurities in dilute spin-polarized neutron matter have established connections to the physics of the unitary Fermi gas and provided microscopic constraints on the time-odd components of nuclear energy density functionals \cite{forbes,roggero,vidana}. The proton polaron problem has recently been revisited by Tajima et al.~\cite{tajima} within an in-medium $T$-matrix approach employing a separable neutron-proton interaction, revealing the emergence of attractive and repulsive polaron branches at subnuclear densities and the competition between polaron formation and deuteron binding. These authors have also demonstrated how the proton polaron energy can provide an alternative route to determining the nuclear symmetry energy \cite{review,corr}, a quantity that is constrained by nuclear experiments and astrophysical observations \cite{li08,lattimerlim13} and that governs the structure of neutron stars. These developments motivate extending microscopic investigations of proton polarons to higher densities with realistic nuclear interactions derived from chiral effective field theory \cite{epelbaum09,machleidt11,hebeler,drischler19}, where the role of three-nucleon forces in determining both the energetic and dynamical properties of baryonic impurities is expected to become increasingly important.

\section{Methods: Proton self-energy in the impurity limit}
We consider one proton of momentum $\mathbf k$ in infinite, homogeneous neutron matter of density $n$. The neutron background is spin saturated and is described in the unpaired (normal) phase. We use $\hbar=c=k_{\rm B}=1$ and measure single-particle energies relative to the corresponding free rest mass. The reference momentum $\kf=(3\pi^2n)^{1/3}$ is fixed by the neutron density at all temperatures. For a single proton polaron, there is no corresponding Fermi surface. The neutron momentum occupation probability in the quasiparticle approximation is given by
\begin{equation}
 f_n(q)=\frac{1}{1+e^{(\varepsilon_n(q)-\mu_n)/T}}
\end{equation}
with the neutron chemical potential $\mu_n$ set by the normalization condition
\begin{equation}
n=2\int\!\frac{d^3q}{(2\pi)^3}f_n(q).
\end{equation}
At zero temperature $f_n(q)=\theta(\kf-q)$. 

In this work, we employ a chiral N3LO two-body interaction together with the corresponding N2LO three-body interaction, both regulated at a cutoff scale of $\Lambda=450\,\mev$~\cite{n3lo450_1}. The unique low-energy constants of the three-body interaction are fitted to the binding energies of $A=3$ nuclei and the $^{3}$H-$^{3}$He Gamow-Teller matrix element~\cite{n3lo450_2}.

Single-particle properties of the proton polaron are investigated through the nucleon self-energy $\Sigma_p$ calculated self-consistently up to second order in many-body perturbation theory. The associated perturbation theory diagrams are shown in Figure~\ref{fig:diagrams}, and additional details can be found in Refs.~\cite{holt13,holt16}.  
At first order [diagram (1a) in Fig.~\ref{fig:diagrams}], the proton couples to one occupied neutron through the NN force and to a pair of occupied neutrons through the 3N force. In terms of fully antisymmetrized matrix elements, the result for an external proton state $k$ is
\begin{align}
 \Sigma^{(1)}_p(k)={}&\sum_h f_h\langle kh|\overline V_{NN}|kh\rangle \nonumber\\
 &+\tfrac12\sum_{hh'} f_h f_{h'}\langle khh'|\overline V_{3N}|khh'\rangle .\label{eq:hf}
\end{align}
The sum over neutron states includes both momentum and spin degrees of freedom, and an average over the external proton spin is assumed. Contracting one neutron line of the three-body force with $f_n$ defines a medium-dependent two-body interaction
\begin{equation}
    \langle pq|\overline V_{3N}^{\rm med}|p'q'\rangle = \sum_r f_r\langle pqr|\overline V_{3N}|p'q'r\rangle\,,\label{eq:med3n}
\end{equation}
which has been shown to provide a reasonable approximation to the effects of three-body forces in many-body calculations~\cite{med3n}.

At second order the intermediate state contains a proton of momentum $\mathbf p$, a neutron of momentum $\mathbf q$, and a neutron hole of momentum $\mathbf h$. With $\mathbf p=\mathbf k+\mathbf h-\mathbf q$ and $\mathcal V=\overline V_{NN}+\overline V_{3N}^{\rm med}$, the second-order contribution takes the form
\begin{align}
 \Sigma^{(2a)}_p(k,\omega)={}&\sum_{hq}\frac{f_n(h)[1-f_n(q)]\,
 |\mathcal V_{k h,p q}|^2}{\omega+\varepsilon_n(h)-\varepsilon_p(p)-\varepsilon_n(q)+i0^+}.
 \label{eq:second}
\end{align}
Here the spin sum also includes the intermediate-state proton. Since the intermediate particle states are explicitly identified as a proton and a neutron, the usual symmetry factor of $1/2$ is canceled by the two equivalent isospin assignments of the intermediate particles. In addition, the second-order two-hole–one-particle contribution, diagram (2b) of Figure~\ref{fig:diagrams}, vanishes identically in the impurity limit, since charge conservation would require at least one of the hole states to be a proton. The real part of Eq.~\eqref{eq:second} is obtained by taking the principal value of the integral and contributes to the proton quasiparticle dispersion relation, while the imaginary part arises from intermediate states satisfying energy conservation and determines the proton quasiparticle decay width.

The energy-momentum dispersion relations for protons and neutrons satisfy
\begin{align}
 \varepsilon(k)&=k^2/(2m)+U(k),\nonumber\\
 U(k)&=\mathrm{Re}\,\Sigma(k,\varepsilon(k)).
 \label{eq:pole}
\end{align}
Since there is only a single proton impurity, the neutron spectrum is determined self-consistently without feedback from the proton. We employ a self-consistent quasiparticle approximation in which the neutron single-particle energies are determined iteratively from Eq.~\eqref{eq:pole}. At each iteration, we update the neutron chemical potential at fixed density, the occupation probabilities, and the intermediate-state energies entering the first- and second-order self-energy contributions and the contracted 3N force. Once the neutron spectrum has converged, an analogous iterative procedure is performed for the proton, updating only the intermediate proton energy in the denominator of Eq.~\eqref{eq:second}.

Throughout this work, NN and NN+3N denote separate self-consistent calculations performed without and with three-nucleon forces, respectively. Their difference therefore includes the response of the intermediate spectra to the change of interaction.

\begin{figure*}[t]
\centering
\includegraphics[width=2\columnwidth]{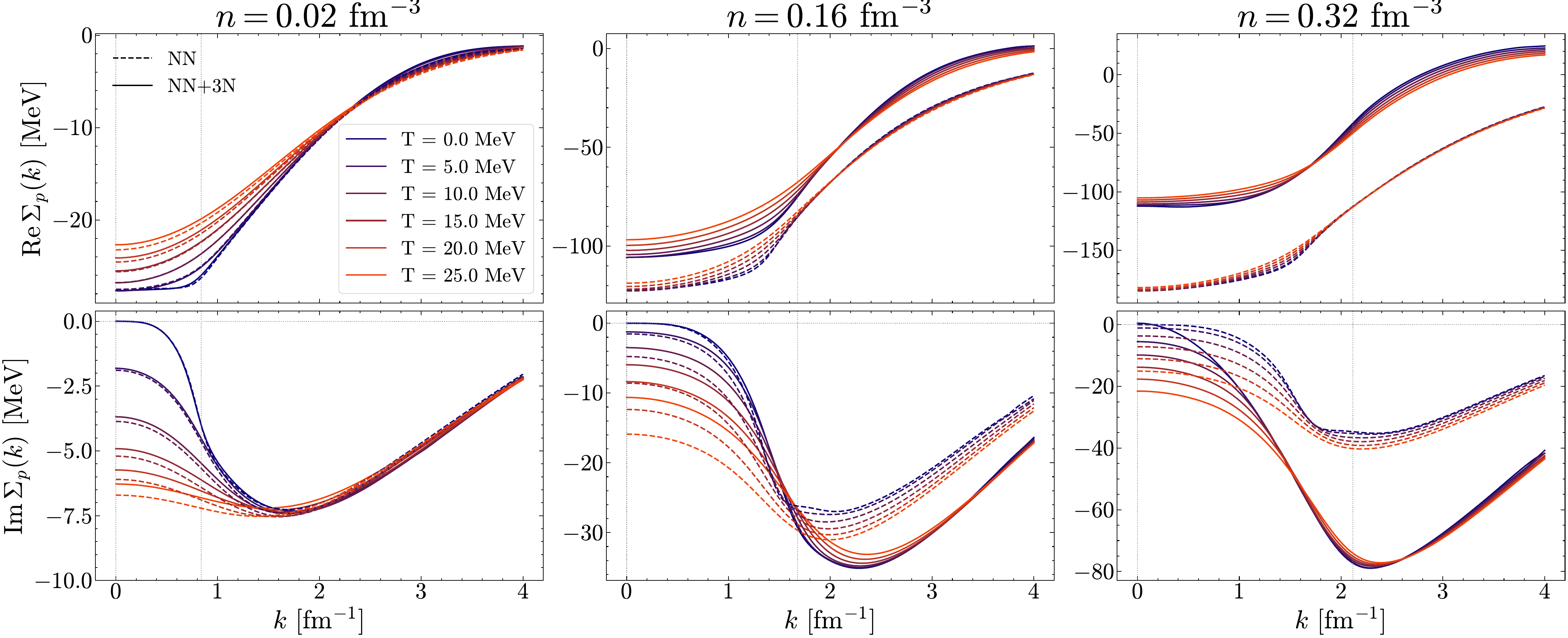}
\caption{Real (upper row) and imaginary (lower row) parts of the on-shell proton self-energy as functions of proton momentum. From left to right the neutron density is $0.02$, $0.16$, and $0.32\,\unitn$. Solid and dashed curves show NN+3N and NN results, respectively. Colors label temperatures from 0 to 25 MeV in steps of 5 MeV. Vertical dotted lines locate the neutron $\kf$.}
\label{fig:sigma}
\end{figure*}

The momentum-dependent proton effective mass \(m_p^*(k)\) is obtained from the quasiparticle dispersion relation according to
\begin{equation}
\frac{d\varepsilon_p(k)}{dk}=\frac{k}{m_p^*(k)},
\end{equation}
or equivalently,
\begin{equation}
\frac{m_p^*(k)}{m_p}
=\left[1+\frac{m_p}{k}\frac{dU_p(k)}{dk}\right]^{-1}.
\label{mstar}
\end{equation}
The effective mass is determined by the momentum dependence of the on-shell potential \(U_p(k)\), irrespective of its absolute magnitude. Since \(U_p(k)=\mathrm{Re}\,\Sigma_p(k,\varepsilon_p(k))\), the total derivative in Eq.\ \eqref{mstar} accounts for both the explicit momentum dependence and the implicit energy dependence of the proton self-energy. The effective mass can therefore be decomposed into contributions from the \(k\)-mass and the \(\omega\)-mass according to
\begin{equation}
\frac{m_p^*(k)}{m_p}
=\frac{m_p^k(k)}{m_p}
\frac{m_p^\omega(k)}{m_p},
\end{equation}
where the latter is related to the quasiparticle residue through
\begin{equation}
Z_p(k)=\frac{m_p}{m_p^\omega(k)}
=\left[1-\left.\frac{\partial\mathrm{Re}\,\Sigma_p(k,\omega)}
{\partial\omega}\right|_{\omega=\varepsilon_p(k)}\right]^{-1}.
\label{eq:res}
\end{equation}
The quasiparticle residue also enters the relation between the imaginary part of the proton self-energy and the quasiparticle lifetime. Defining the on-shell damping scale as \(\gamma_p(k)=-\mathrm{Im}\,\Sigma_p(k,\varepsilon_p(k))\), the full width at half maximum of an isolated, narrow quasiparticle peak is approximately
\begin{equation}
\Gamma_p(k)=2Z_p(k)\gamma_p(k).
\end{equation}
More generally, the full energy dependence of the proton self-energy determines the spectral function
\begin{equation}
A_p(k,\omega)=-2\,\mathrm{Im}
\left[\omega-\frac{k^2}{2m_p}
-\Sigma_p(k,\omega)\right]^{-1}.
\end{equation}

\section{Results}

\subsection{Momentum dependence of the complex self-energy}

We first present results for the density- and temperature-dependent real and imaginary components of the proton polaron self-energy. In Figure~\ref{fig:sigma} we show the real part of the self-energy in the top row and the imaginary part in the bottom row. The left, middle, and right columns correspond to the densities $n=0.02, 0.16, 0.32\,\unitn$, respectively. The dashed curves include two-body forces alone, while the solid curves include both two-body and three-body forces in the calculation of the proton and neutron self-energies. The different colors, ranging from dark blue to orange, indicate increasing temperatures from $T=0$ to $T=25$\,MeV.

With two-nucleon forces alone, the proton quasiparticle energy at $k=0$ decreases monotonically with increasing density: $U_p(0)\simeq -28$\,MeV, $-122$\,MeV, and $-185$\,MeV at  $n=0.02, 0.16$, and $0.32\,\unitn$. At zero temperature the potential varies little below $k\simeq0.8\,\unitk$ across all densities. Beyond $k\simeq0.8\,\unitk$, the polaron self-energy increases monotonically. This behavior is expected because larger proton momenta generally correspond to larger relative momenta of the interacting proton-neutron pair, which samples less attractive diagonal NN matrix elements at the Hartree-Fock level. Second-order self-energy effects also play a role. At $T=0$ and $k=0$, the energy denominator of the second-order contribution to the self-energy in Eq.~\eqref{eq:second} is always nonpositive, leading to overall attraction. However, as the polaron momentum increases, intermediate states with energies below the initial energy become accessible. The denominator can then have either sign, which can produce cancellations between attractive and repulsive contributions. From Figure~\ref{fig:sigma}, we find that thermal effects are most pronounced at low proton momenta, where increasing the temperature raises the polaron energy in a similar way to what we previously found when increasing the momentum. In the real part of the self-energy, temperature effects become minimal beyond momenta of $k\simeq 2\,\unitk$.

In the lower panels of Figure~\ref{fig:sigma}, we see that at $T=0$ the imaginary part of the proton polaron self-energy starts at zero and decreases strongly as the momentum is initially increased. This can be attributed to the opening of proton decay channels with increasing momentum. With two-body forces alone, we see that the imaginary self-energy reaches a minimum of ${\rm Im}\Sigma(k) \simeq -7.7$\,MeV, $-27$\,MeV, and $-35$\,MeV at  $n=0.02, 0.16$, and $0.32\,\unitn$ at values of the momentum in the vicinity of $k\simeq 1.5\,\text{--}\,2.0\,\unitk$. The imaginary part of the self-energy in the low-momentum region is dominated by phase space effects. For larger polaron momenta, Pauli blocking effects become less important, and instead the imaginary part of the self-energy arises from a competition between the increased collision rate caused by higher polaron velocities and the neutron-proton scattering cross section that can decrease as the momentum increases. For comparison, analytical expressions for the decay rate of a mobile impurity in a zero-temperature Fermi gas with a weak attractive contact interaction have found \cite{trefzger13} that the decay rate increases as $k^4$ below the Fermi momentum and becomes asymptotically linear in $k$ at large momenta. The suppression of proton damping at large momenta observed in Figure~\ref{fig:sigma} may therefore reflect the nontrivial momentum dependence of the nuclear interaction and the underlying single-particle spectra.


In the top and bottom panels of Figure~\ref{fig:sigma} we also show the effects of three-body forces on the real and imaginary parts of the proton self-energy. Three-body forces have been shown \cite{holt13} to generically give rise to repulsive contributions to the real part of the nucleon self-energy in nuclear matter. We find the same effects in the present study. In particular, at $n=0.16\,\unitn$ the zero-temperature real self-energy at $k=0$ rises from about $-122$\,MeV to approximately $-105$\,MeV due to three-body forces. At twice saturation density, the effect from three-nucleon forces is even stronger and leads to an increase of about $75$\,MeV in the real self-energy. This shift is mostly momentum independent as shown in the upper middle and upper right panels of Fig.~\ref{fig:sigma}.

The introduction of three-body forces has a more complicated effect on the imaginary part of the proton self-energy in neutron matter. At low densities and low proton momenta, three-body forces tend to reduce the strength of the imaginary self-energy. However, at larger densities and larger proton momenta, three-body forces can significantly strengthen the imaginary self-energy. For instance, at twice saturation density and a proton momentum of $k=2.0\,\unitk$ three-nucleon forces approximately double the strength from ${\rm Im}\Sigma \simeq -35$\,MeV to $-75$\,MeV. This is likely due to the strong enhancement in the proton and neutron effective masses at high densities, which increases the scattering phase space. Increasing contributions from the squared 3N matrix elements may also play a role. At low polaron momenta, one also finds that finite temperature effects play a significant role in enhancing the imaginary self-energy, largely through the opening of phase space channels that are otherwise Pauli blocked. These thermal effects become negligible for momenta beyond $k\simeq 1.5\,\unitk$ across all densities.

\begin{figure}[t]
\includegraphics[width=\columnwidth]{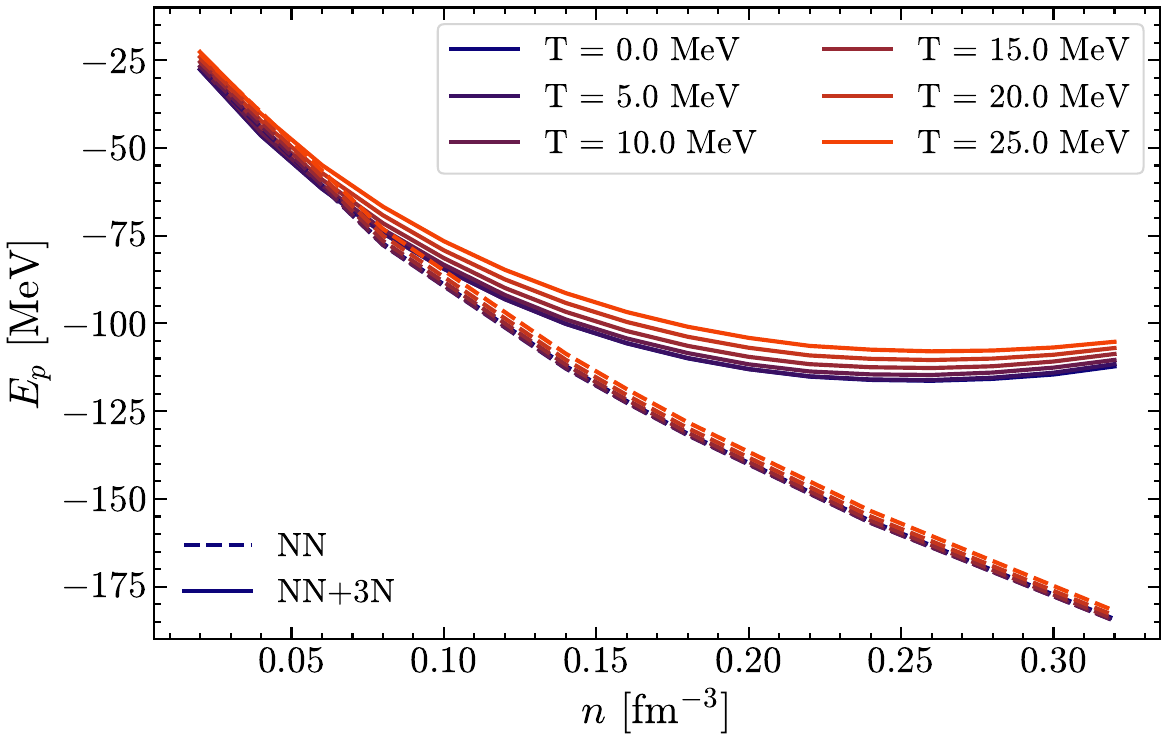}
\caption{Zero-momentum polaron energy $E_p$ versus neutron density for the six temperatures in Fig.~\ref{fig:sigma}. Solid curves include 3N forces and dashed curves include only NN forces.}
\label{fig:energy}
\end{figure}

In Figure~\ref{fig:energy}, we plot the density dependence of the proton polaron energy $E_p \equiv \mathrm{Re}\,\Sigma_p(k=0)$. With NN forces alone $E_p$ decreases continuously, reaching approximately $-185$ MeV at $0.32\,\unitn$ for $T=0$. Including 3N forces, one finds a qualitatively different trend where the zero-temperature polaron energy exhibits a minimum near $0.24\,\unitn$ with $E_p\simeq-116$ MeV. Increasing the density then leads to a gradual increase in the polaron energy to about $E_p \simeq -110$ MeV at $0.32\,\unitn$. Thus, at the highest densities considered, the modest change in the full polaron energy conceals a rapidly growing difference from the NN calculation. The net shift due to three-body forces grows from less than 1 MeV at $0.02\,\unitn$ to about 17 MeV at $0.16\,\unitn$ and approximately 75 MeV at $0.32\,\unitn$.

Considering the effects of nonzero temperature in Figure~\ref{fig:energy}, we see that heating weakens the binding of a stationary proton. For NN+3N forces, the shift in quasiparticle energy is about 10 MeV across most of the density region $0.08 - 0.32\,\unitn$. At all six temperatures, the shallow minimum remains visible and $E_p$ remains negative throughout the density interval. At low densities, the formation of a proton polaron competes with that of a deuteron-like bound state \cite{tajima}. The medium modifications of light nuclear clusters have been investigated extensively in Refs.\ \cite{roepke09,typel10,roepke11} within a quantum statistical framework incorporating nucleon self-energy shifts and Pauli blocking effects. In particular, with increasing density, Pauli blocking progressively reduces the deuteron binding energy until the bound state merges with the two-nucleon continuum, a phenomenon known as the Mott transition. Although the vacuum deuteron binding energy provides a useful reference scale, determining the density at which the proton polaron becomes energetically favored requires accounting for both medium modifications of the deuteron binding energy and the removal of a neutron from the surrounding Fermi sea. The single-particle calculation in this work follows only the branch displayed in Fig.~\ref{fig:energy}.

\begin{figure}[t]
\includegraphics[width=\columnwidth]{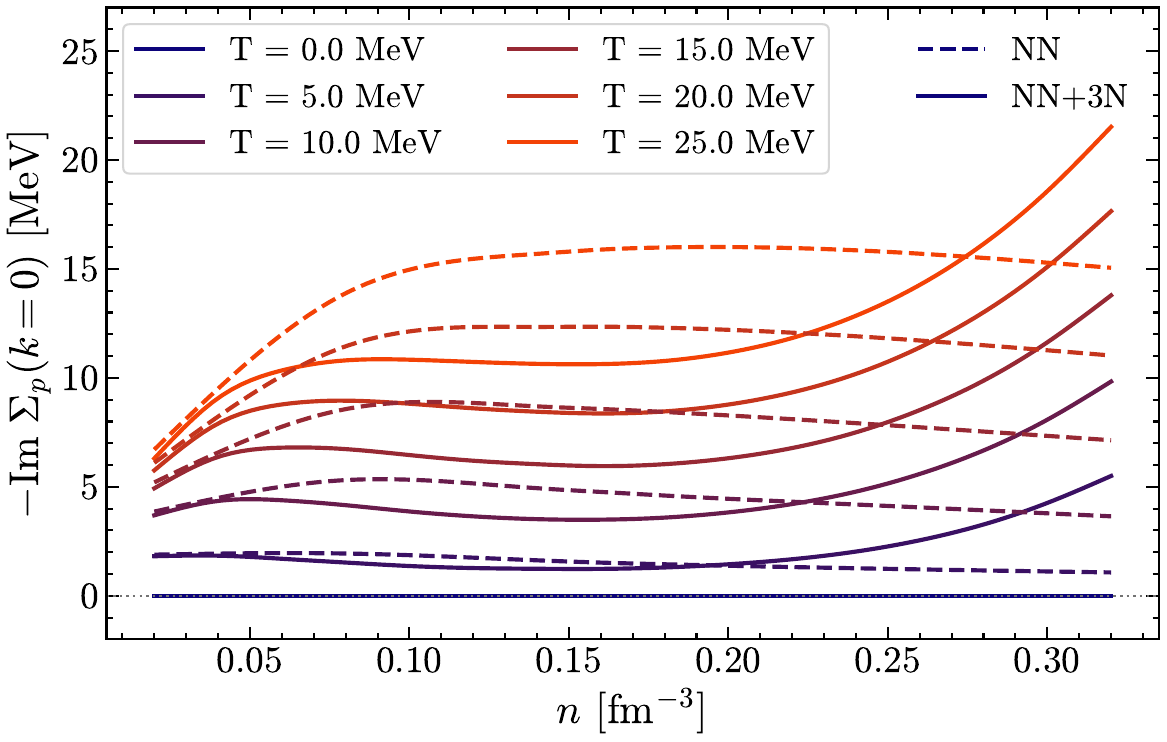}
\caption{On-shell damping $\gamma_p(0)=-\mathrm{Im}\,\Sigma_p(0,E_p)$ versus density. Solid and dashed curves and temperature colors follow Fig.~\ref{fig:sigma}.}
\label{fig:width}
\end{figure}

In Figure~\ref{fig:width}, we plot the imaginary part of the proton self-energy at $k=0\,\unitk$ as a function of the neutron number density. At zero temperature, the imaginary part vanishes as expected, since the proton at the bottom of a stable dispersion cannot lose energy by creating a neutron particle-hole excitation. Heating supplies occupied neutron states above $\kf$ and empty states below it, opening scattering channels even for a stationary proton. At the lowest densities considered, $n\le 0.05\,\unitn$, the temperature dependence becomes noticeably weaker above $T\simeq 15$\,MeV. This behavior is consistent with the gradual loss of neutron degeneracy, since the corresponding neutron Fermi energy is approximately 15 MeV at the lowest density $n\approx 0.02\,\unitn$. At higher densities, the neutron medium remains appreciably degenerate throughout the temperature range considered, and the quasiparticle damping retains a significant temperature dependence.

\begin{figure*}[t]
\centering
\includegraphics[width=2\columnwidth]{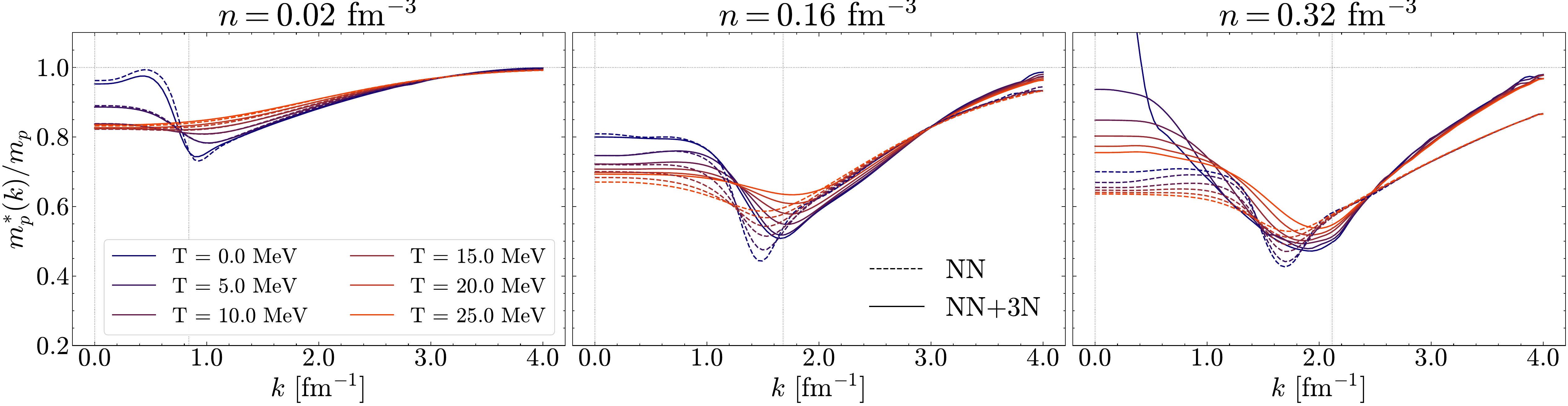}
\caption{Effective-mass ratio $m_p^*(k)/m_p$ at (a) $0.02$, (b) $0.16$, and (c) $0.32\,\unitn$. Line colors and styles follow Fig.~\ref{fig:sigma}. Dotted lines mark the free mass and the neutron Fermi momentum. The cold NN+3N curve in (c) extends above the displayed scale at low $k$.}
\label{fig:mk}
\end{figure*}

As shown in Figure~\ref{fig:width}, the inclusion of three-nucleon forces has different effects at moderate ($n\le 0.24\,\unitn$) and high densities ($n\ge 0.24\,\unitn$). In the moderate-density regime, we find that the inclusion of three-body forces tends to reduce the strength of the imaginary proton self-energy. This is particularly pronounced at the highest temperature of $T=25$\,MeV shown in the figure, where three-body forces reduce $\gamma_p(0)$ by approximately 30\% over much of the density window. In contrast, at high densities we find that three-body forces enhance the imaginary proton self-energy. At twice saturation density, for instance, the inclusion of 3-nucleon interactions enhances the imaginary self-energy by approximately 30\% across all temperatures. To better understand the origin of this behavior, we have performed additional calculations to disentangle the effects of three-nucleon forces on the scattering matrix elements and the single-particle energies entering Eq.\ \eqref{eq:second}. We find that modifications of the scattering matrix elements are primarily responsible for the suppression of the proton damping at intermediate densities, where destructive interference between the free-space NN interaction and the density-dependent effective two-body interaction generated by three-nucleon forces is observed. Since the density-dependent interaction grows approximately linearly with neutron density, the quadratic contribution can eventually dominate over the interference term, providing an explanation for the enhanced proton damping at high densities.

\begin{figure}[t]
\includegraphics[width=\columnwidth]{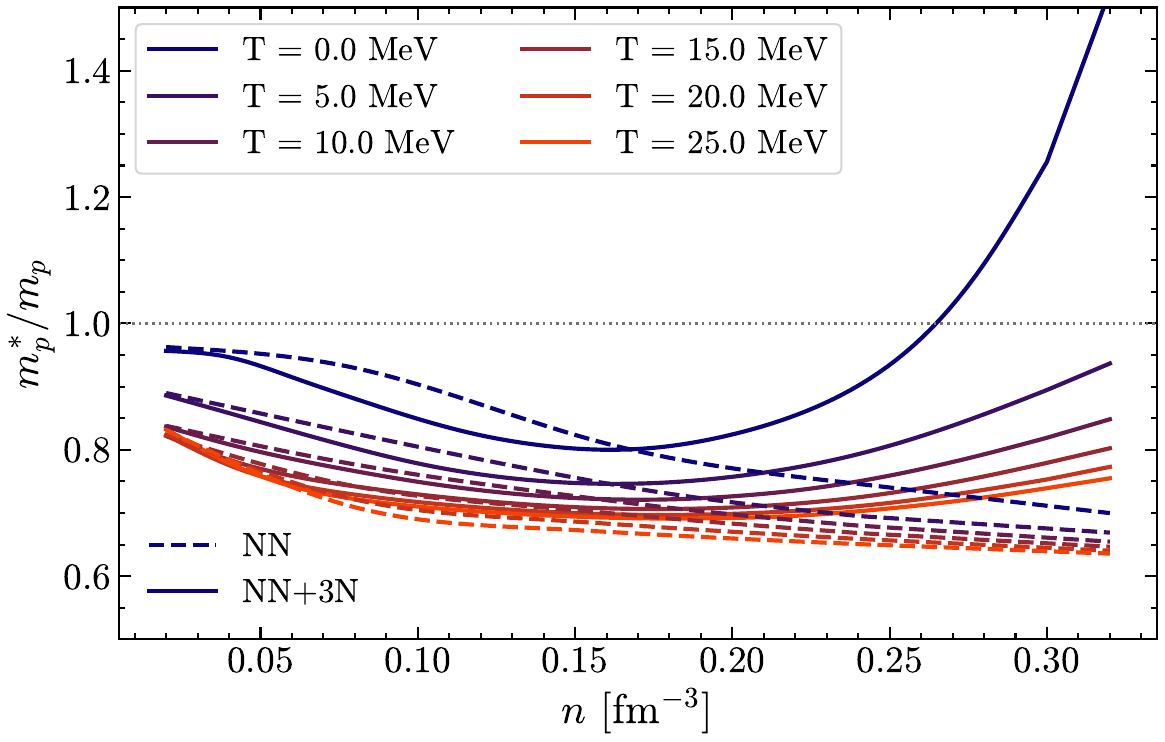}
\caption{Zero-momentum proton effective mass in units of the vacuum proton mass. The density dependence follows from the curvature of the dispersion at each density and temperature. Temperature colors follow Fig.~\ref{fig:sigma}, with solid (dashed) curves for NN+3N (NN).}
\label{fig:m0}
\end{figure}
\begin{figure*}[t]
\centering
\includegraphics[width=2\columnwidth]{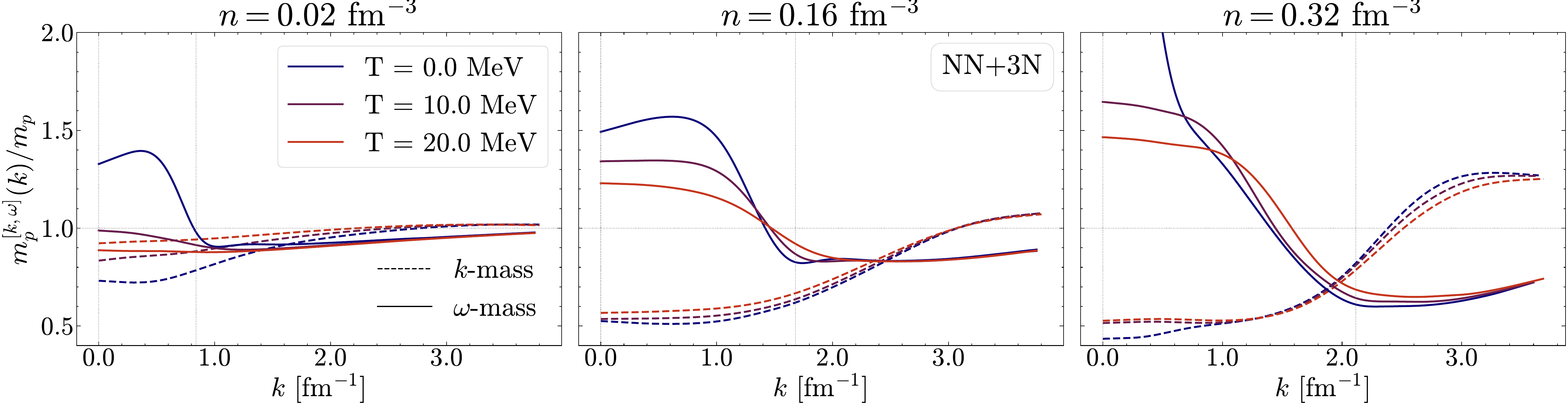}
\caption{Momentum-dependent $k$-mass and $\omega$-mass ratios at (a) $0.02$, (b) $0.16$, and (c) $0.32\,\unitn$ for the NN+3N interaction. Temperature colors follow Fig.~\ref{fig:sigma}, with solid (dashed) curves for $\omega$-mass ($k$-mass). Dotted lines mark the free mass and the neutron Fermi momentum.}
\label{fig:kwmass}
\end{figure*}

\subsection{Effective mass}

The polaron effective mass is a particularly useful quantity to characterize the quasiparticle properties of a lone proton in strongly interacting neutron matter. The effective mass resolves features that are less apparent in the real self-energy itself and controls the proton density of states in neutron-rich systems.

Nucleon effective masses in neutron-rich matter have been extensively studied using a wide range of phenomenological and microscopic many-body approaches~\cite{li2018}. Calculations based on Brueckner-Hartree-Fock methods generally predict a splitting of the proton and neutron effective masses, with $m_n^*>m_p^*$, and a proton effective mass that decreases with density in neutron-rich matter~\cite{vandalen2005,baldo2014}. However, the inclusion of three-body forces tends to reverse this trend at densities beyond nuclear saturation.
Ab initio approaches using interactions from chiral effective field theory have also demonstrated the sensitivity of nucleon effective masses to three-body forces and higher-order many-body correlations~\cite{limholt2021,keller2021,alp2025}. In Ref.~\cite{limholt2021}, the proton effective mass in cold, $\beta$-equilibrated matter was calculated using several chiral NN+3N interactions. At a proton Fermi momentum around $\kf^p = 0.4\,\unitk$, the inclusion of second-order self-energy contributions was found to enhance the proton effective mass from $m_p^*/m_p=0.76\,\text{--}\,0.82$ at the Hartree-Fock level to $m_p^*/m_p=0.87\,\text{--}\,0.98$. Ref.~\cite{alp2025} finds a comparable enhancement of the neutron effective mass over a broad range of densities, with a pronounced increase near twice nuclear saturation density upon the inclusion of three-body forces.

In Figure~\ref{fig:mk}, we plot the momentum-dependent effective mass ratio $m_p^*(k)/m_p$ for the proton polaron, as defined in Eq.~\eqref{mstar}. The three density columns, solid and dashed curves, and temperature colors use the same conventions as in Fig.~\ref{fig:sigma}. In the left panel of Fig.~\ref{fig:mk}, corresponding to a density of $n = 0.02\,\unitn$, the zero-temperature proton effective mass starts near $0.95m_p$, falls to $0.74m_p$ just above the neutron Fermi momentum, and then asymptotically approaches $m_p^* / m_p = 1$ at large momentum $k$. With two-nucleon forces alone, one finds qualitatively similar behavior for the other two densities $n = 0.16\,\unitn$ and $0.32\,\unitn$, except that the proton effective mass at $k=0$ decreases as a function of the density. The inclusion of three-body forces has several important effects. First, we notice that three-body forces tend to shift the minimum in the effective mass toward larger proton momenta. Consequently, three-nucleon forces generally enhance the proton effective mass below the neutron Fermi momentum and reduce it over an intermediate range of higher momenta. However, we also see that three-nucleon forces give rise to larger effective masses at the highest and lowest momenta, which is especially clear at the largest density $n = 0.32\,\unitn$. Increasing the temperature makes the minimum in the effective mass less pronounced, and also generically reduces the overall momentum dependence of the proton effective mass as the increasingly available phase space smooths out the slope of the single-particle energy. Finally, we observe that heating tends to reduce the effects of three-nucleon forces, particularly the enhancement of the low-momentum effective mass at high densities.

At $n = 0.16\,\unitn$, the difference between NN forces and NN+3N forces becomes more pronounced. The minimum in the $T=0$ proton effective mass with NN+3N forces lies near $\kf\simeq1.68\,\unitk$, with $m_p^*/m_p\simeq0.51$. However, when only NN forces are included, the minimum is both smaller ($\simeq0.44$) and displaced toward lower momentum. At the high density of $n = 0.32\,\unitn$, one sees qualitatively similar trends but with the minimum in the momentum-dependent proton effective mass shifted toward higher momenta. At each density, this minimum corresponds to a region of rapid increase in the on-shell potential relative to the kinetic-energy slope. The low-momentum effective mass at $0.32\,\unitn$ is also significantly enhanced by the introduction of 3N interactions, increasing from around $0.7m_p$ to more than $\simeq1.5m_p$ (not depicted in Fig.~\ref{fig:mk}). As can be seen in Fig.~\ref{fig:sigma}(c), three-nucleon forces qualitatively change the momentum dependence of the on-shell proton potential, which becomes slightly more attractive with increasing momentum near $k=0$. The resulting negative curvature of the potential partially cancels the positive curvature of the free kinetic energy, leading to a substantial enhancement of the proton effective mass.

In Figure~\ref{fig:m0} we further investigate these features by plotting the zero-momentum proton effective mass. When considering NN forces alone, the zero-temperature effective mass gradually falls with increasing density from around $0.95m_p$ at density $0.02\,\unitn$ down to about $0.70m_p$ at twice saturation density. Increasing the temperature softens this density dependence by further reducing the effective mass, especially at low densities. When 3-body forces are introduced, the trend is significantly different. The zero-temperature effective mass drops to a minimum value of around $0.80m_p$ near saturation, followed by a pronounced increase at high density such that $m^*_p > m_p$. As in the NN calculation, increasing the temperature weakens the density dependence of the effective mass, lowering the value at the minimum and smoothing out the high-density behavior. This sensitivity to temperature is consistent with the small net dispersion curvature inferred from the real self-energy in Fig.~\ref{fig:sigma}.

To better understand the origin of the momentum and temperature dependence of the proton effective mass, we show in Figure~\ref{fig:kwmass} its decomposition into the $k$-mass and $\omega$-mass at three representative densities. At zero temperature and low momenta, the explicit momentum dependence of the proton self-energy gives rise to a substantial reduction in the $k$-mass, which becomes increasingly pronounced with increasing density. This reduction is partially compensated by the enhancement of the $\omega$-mass associated with the energy dependence of the self-energy. At twice nuclear saturation density, however, the low-momentum $\omega$-mass increases dramatically, more than compensating for the suppression of the $k$-mass and giving rise to the large effective mass enhancement observed in Figure~\ref{fig:m0}. Increasing the temperature strongly suppresses this enhancement of the $\omega$-mass, while the $k$-mass exhibits a comparatively weak temperature dependence. A similar finite-temperature reduction in the $\omega$-mass was suggested \cite{Donati94} to arise from the coupling of single-particle states to low-lying collective vibrations. At higher momenta, the two contributions exhibit qualitatively opposite trends, with the $\omega$-mass falling below the free proton mass and the $k$-mass increasing toward or above it. The rapid decrease in the $\omega$-mass with increasing momentum is largely responsible for the pronounced minima in the total effective mass observed in Figure~\ref{fig:mk}. Since the $\omega$-mass is inversely proportional to the quasiparticle residue, Eq.\ \eqref{eq:res}, its strong enhancement at low momenta and high densities also implies a substantial depletion of the proton quasiparticle strength.

\subsection{Proton spectral function}
\label{sec:spectral}

\begin{figure*}[t]
\centering
\includegraphics[width=\textwidth]{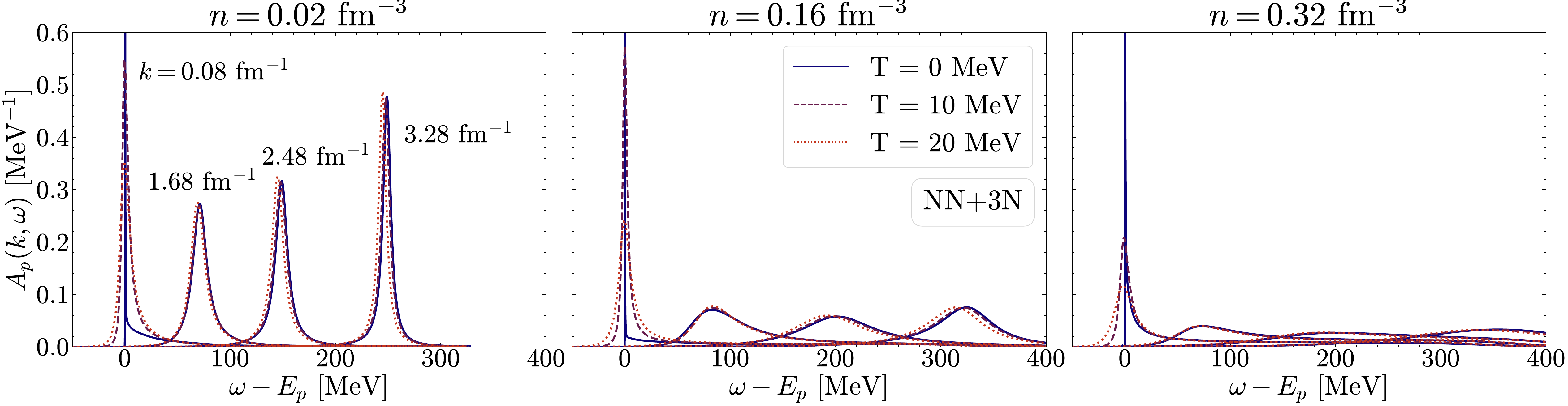}
\caption{Proton spectral function at neutron densities $n=0.02$, $0.16$, and $0.32\,\unitn$ (left to right) for the NN+3N interaction. In each panel the four sets of curves correspond, in order of increasing peak energy, to $k=0.08$, $1.68$, $2.48$, and $3.28\,\unitk$. Solid blue, dashed purple, and dotted red curves denote $T=0$, 10, and 20 MeV, respectively. Energies are measured relative to $E_p$ at each density and temperature. The sharpest low-momentum peaks extend above the plotted range.}
\label{fig:spectralT}
\end{figure*}

The proton spectral function \(A_p(k,\omega)\) provides a unified description of the single-particle properties of the proton impurity discussed in the preceding sections. In the vicinity of a well-defined quasiparticle pole, the position, width, and integrated strength of the spectral peak are directly related to the quasiparticle energy, inverse lifetime, and residue, respectively. The spectral function additionally contains information about the fragmentation of single-particle strength arising from many-body correlations and thus provides a means of assessing the validity of the quasiparticle approximation over a wide range of densities, temperatures, and momenta.

In Figure~\ref{fig:spectralT}, we show the proton spectral function at four representative momenta for neutron densities ranging from \(n=0.02\) to \(0.32\,\unitn\) and temperatures up to \(T=20\) MeV. To facilitate comparisons between different thermodynamic conditions, we measure excitation energies relative to the zero-momentum polaron energy $E_p$, thereby removing the density- and temperature-dependent shift of the dispersion minimum. An interesting feature of the zero-temperature spectral functions is that they exhibit no strength at energies $\omega-E_p<0$ for any of the densities and momenta considered. This follows from energy conservation, since the creation of neutron particle-hole excitations requires a nonnegative energy transfer to the medium, while the intermediate proton energy is bounded from below by $E_p$. At finite temperatures, thermally excited neutrons can instead transfer energy to the proton, resulting in a redistribution of spectral strength below $E_p$.  At $k=0.08\,\unitk$ the sharp peak near $\omega-E_p=0$ therefore broadens with increasing temperature at all three densities. At the three higher momenta the proton can transfer energy to the neutron medium even at $T=0$, resulting in a finite quasiparticle width.

Interestingly, increasing the temperature to $T=20$ MeV produces comparatively little additional broadening of the spectral peaks at the three higher momenta. This behavior is reminiscent of the familiar result from Fermi liquid theory \cite{Chubukov12} for the quasiparticle decay rate in the vicinity of the Fermi surface:
\begin{equation}
\Gamma(\omega,T)\propto(\omega-\mu)^2+\pi^2T^2,
\end{equation}
where \(\mu\) denotes the chemical potential. Although the proton Fermi surface is absent in the impurity limit, a similar physical argument applies. At sufficiently large proton excitation energies, the phase space available for the creation of neutron particle-hole pairs is already substantial at zero temperature and is therefore relatively insensitive to thermal smearing of the neutron Fermi surface. 

Figure~\ref{fig:spectralT} also shows a substantial broadening of the finite-momentum quasiparticle distributions with increasing neutron density. This density dependence is particularly evident for the $k=2.48\,\unitk$ peak. Although increasing the density enhances Pauli blocking of final neutron states, it simultaneously increases the number of neutrons available for scattering. The competition between these two effects can be illustrated by the analytical results of Trefzger and Castin \cite{trefzger13} for an equal-mass impurity interacting weakly with a Fermi gas through a contact interaction. At zero temperature and fixed impurity momentum $k$, the second-order decay rate is independent of density for $k<k_F$, whereas for $k\gg k_F$ it increases linearly with density. Consequently, substantial broadening of the high-momentum spectral peaks can be expected from phase-space considerations alone, even in the absence of an explicit density dependence of the interaction. At twice saturation density the finite-momentum distributions overlap over much of the energy range shown.

In addition to the substantial broadening of the spectral distributions, we observe a systematic shift of the finite-momentum quasiparticle peaks toward higher excitation energies with increasing neutron density. This behavior reflects the increasingly strong momentum dependence of the real part of the proton self-energy, as seen in Figure~\ref{fig:sigma}. In particular, the excitation energy $\varepsilon_p(k)-E_p=k^2/(2m_p)+U_p(k)-U_p(0)$ increases as the difference between the finite- and zero-momentum proton potentials grows with density. At $k=2.48\,\unitk$ the peak moves from $\omega-E_p\simeq150$ MeV at $n=0.02\,\unitn$ to about 200 MeV at saturation, while its height falls from about 0.32 to $0.06\,\mathrm{MeV}^{-1}$.

\begin{figure}[t]
\centering
\includegraphics[width=\columnwidth]{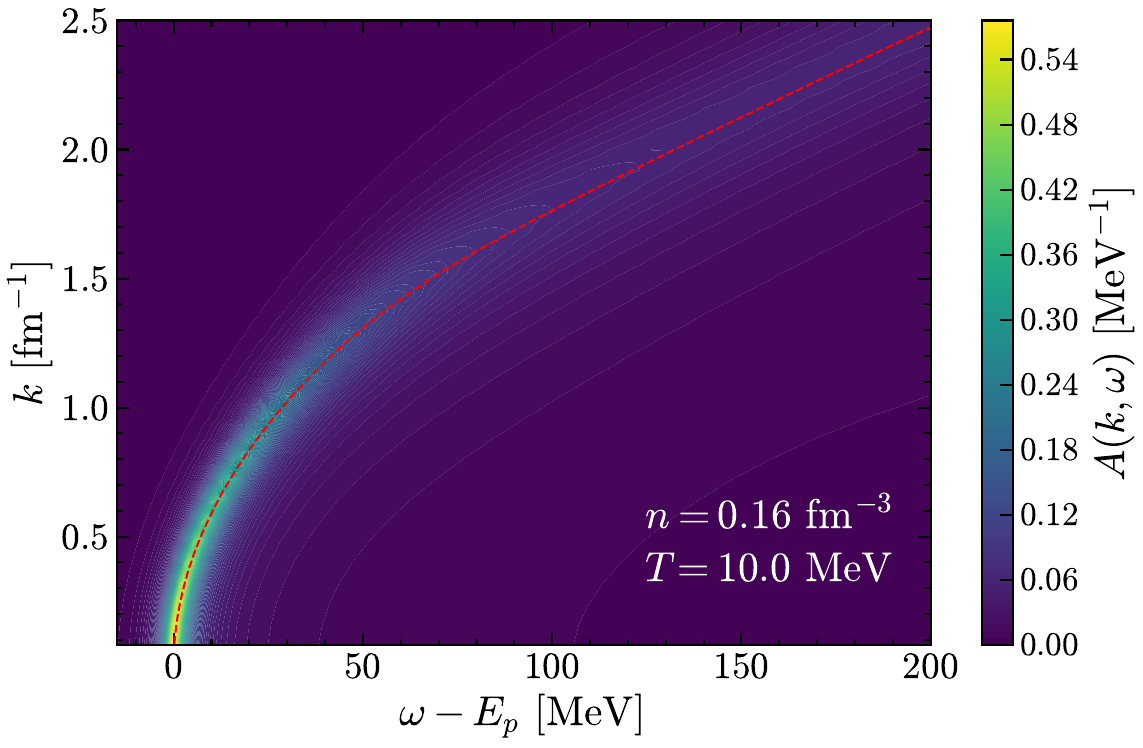}
\caption{Proton spectral function $A_p(k,\omega)$ in $\mathrm{MeV}^{-1}$ at $n=0.16\,\unitn$ and $T=10$ MeV for the NN+3N interaction. The red dashed curve shows the on-shell quasiparticle energy $\varepsilon_p(k)-E_p$. A horizontal cut gives the energy distribution at fixed proton momentum.}
\label{fig:spectralmap}
\end{figure}

In Figure~\ref{fig:spectralmap} we follow an excitation continuously in momentum at saturation density and $T=10$ MeV. For $k\lesssim1\,\unitk$ the spectral strength is concentrated in a narrow band about the quasiparticle dispersion. The band broadens in energy as $k$ approaches the neutron Fermi momentum, $\kf\simeq1.68\,\unitk$. At $k\simeq2\,\unitk$ the strength extends considerably farther on the high-energy side of the dispersion than on the low-energy side. The on-shell energy still locates the main concentration of strength, but a symmetric peak specified by a single width would fail to capture this tail.

\subsection{Connection to the nuclear symmetry energy}

The nuclear symmetry energy characterizes the isospin dependence of the nuclear matter equation of state and is a key ingredient in extending the equation of state of symmetric nuclear matter to neutron-rich environments encountered in astrophysical systems~\cite{li08,lattimerlim13}. Although the nuclear symmetry energy around saturation density is constrained by nuclear experiment and astrophysical observation~\cite{li2013, zhang2019}, its density dependence remains an active subject of investigation. The symmetry energy at low densities ($\lesssim 0.04\,\unitn$) influences charged-current interactions in the supernova neutrinosphere~\cite{roberts2012,shin2024}, while at densities around $0.06$–$0.10\,\unitn$ it can help predict the location of the crust-core transition in neutron stars \cite{crust2011} and the frequencies of crust-core interface oscillations \cite{Neill25}. At densities well above nuclear saturation, the density dependence of the symmetry energy helps govern the radii and tidal deformabilities of neutron stars~\cite{lattimer2001,zhangli2019}.

\begin{figure}[t]
\includegraphics[width=\columnwidth]{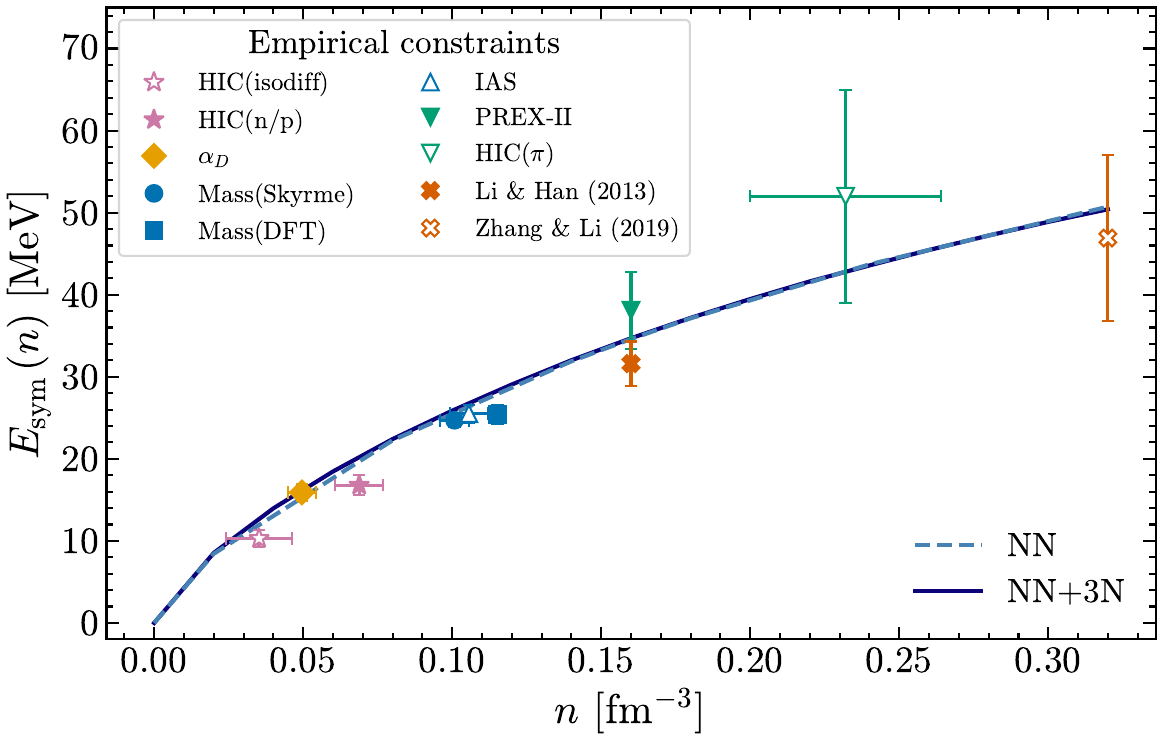}
\caption{Nuclear symmetry energy estimated from the zero-temperature proton polaron energy for NN (dashed) and NN+3N (solid) interactions. Empirical constraints inferred from nuclear experiments and astrophysical observations are shown for comparison (see Refs.~\cite{lynch2022, li2013, zhang2019}).}
\label{fig:sym}
\end{figure}

The proton polaron energy provides an alternative microscopic route to estimating the density dependence of the nuclear symmetry energy. In isospin-asymmetric matter at zero temperature, the difference between neutron and proton chemical potentials describes the net energy cost of converting a proton into a neutron at fixed density
\begin{equation}
 \mu_n-\mu_p=2\left(\frac{\partial E}{\partial \delta}\right)_n\,,
\end{equation}
where $E$ is the energy per nucleon, $\delta=(n_n-n_p)/n$ is the isospin asymmetry parameter at total density $n=n_n+n_p$. For an analytic expansion of the energy per nucleon in powers of the isospin asymmetry, $E = E_{\rm SNM} + S_2\delta^2+S_4\delta^4+\cdots$, the energy relation in the polaron impurity limit reduces to
\begin{equation}
 \frac{\mu_n^{\rm PNM}-E_p}{4}=S_2+2S_4+\cdots.
 \label{eq:sym}
\end{equation}
We note that many-body perturbation theory at zero temperature also generates nonanalytic contributions to the isospin-asymmetry expansion beginning at order $\delta^4\ln|\delta|$ \cite{Kaiser15,Wellenhofer16,Wen21}. Although these contributions vanish in pure neutron matter, their derivatives with respect to the isospin asymmetry remain finite and contribute to the chemical potential difference. Within the parabolic approximation, in which terms beyond quadratic order in the isospin asymmetry are neglected, the nuclear symmetry energy can therefore be extracted from the proton polaron energy according to
\begin{equation}
E_{\rm sym}(n)\equiv S_2(n)\simeq
\frac{\mu_n^{\rm PNM}(n)-E_p(n)}{4}.
\label{eq:esym}
\end{equation}
Both $\mu_n^{\rm PNM}$ and $E_p$ are measured relative to their respective nucleon rest masses. The neutron chemical potential enters Eq.~\eqref{eq:esym} because the conversion of a neutron into a proton at fixed total density involves both the removal of a neutron and the addition of a proton, as emphasized in the correction to the polaron relation in Refs.~\cite{review,corr}.

In Figure~\ref{fig:sym} we plot the symmetry energy extracted from Eq.\ \eqref{eq:esym} as a function of the total baryon density $n$. At nuclear saturation density, we obtain a symmetry energy of approximately 35 MeV and a corresponding slope parameter $L=3n_0(\partial E_{\rm sym}/\partial n)_{n_0}\simeq 62$ MeV. With increasing density, the symmetry energy continues to rise, albeit with a progressively smaller slope, reaching approximately 50 MeV at twice nuclear saturation density. A particularly striking feature of Figure~\ref{fig:sym} is the insensitivity of the extracted symmetry energy to the inclusion of three-nucleon forces. This has been observed in previous Fermi liquid theory investigations~\cite{Holt12} of nuclear matter, but the result depends to some extent on the detailed values of the 3NF low-energy constants. As shown in Figure~\ref{fig:energy}, three-nucleon forces increase the proton polaron energy by approximately 75 MeV at twice nuclear saturation density. According to Eq.\ \eqref{eq:sym}, the near coincidence of the NN and NN+3N curves in Figure~\ref{fig:sym} therefore implies a comparable repulsive contribution to the neutron chemical potential. For comparison, we include in Figure~\ref{fig:sym} empirical constraints on the density dependence of the nuclear symmetry energy obtained from analyses of intermediate-energy heavy-ion collisions, electric dipole polarizabilities, nuclear masses, isobaric analog states, and neutron skin thickness measurements \cite{lynch2022}. At nuclear saturation density, the constraint from Li and Han is based on a compilation of 28 analyses of nuclear laboratory experiments and astrophysical observations~\cite{li2013}. At twice nuclear saturation density, the constraint from Zhang and Li is derived from observational bounds on neutron star masses, radii, and tidal deformabilities~\cite{zhang2019}. We emphasize, however, that the extraction of the symmetry energy from the proton polaron energy is sensitive to higher-order terms in the isospin-asymmetry expansion, whose quantitative importance warrants further investigation.

Overall, the symmetry energy extracted from the properties of the proton polaron agrees well with various constraints from nuclear experiment and astrophysical observation.


\section{Conclusions}

In the present work, we have investigated the properties of proton polarons in homogeneous neutron matter at zero and finite temperature starting from realistic two- and three-nucleon interactions derived from chiral effective field theory. Employing self-consistent many-body perturbation theory up to second order, we have calculated the complex, momentum- and energy-dependent proton self-energy for neutron densities in the range $0.02\leq n\leq 0.32\,\unitn$ and temperatures up to $T=25$ MeV. From the resulting self-energies, we have extracted the proton polaron energy, effective mass, quasiparticle damping, and spectral function.

We find that three-nucleon forces play an increasingly important role in determining the properties of proton impurities with increasing neutron density. Whereas the zero-temperature proton polaron energy decreases monotonically with density when considering two-nucleon forces alone, the inclusion of three-nucleon forces gives rise to a minimum of approximately $-116$ MeV at $n\simeq 0.24\,\unitn$. At twice nuclear saturation density, three-nucleon forces reduce the binding of the proton impurity by approximately 75 MeV. In comparison, finite-temperature effects on the proton polaron energy are relatively modest over the range of densities considered.

A particularly interesting finding is the strong enhancement of the zero-momentum proton effective mass at supranuclear densities upon inclusion of three-nucleon forces. By decomposing the effective mass into contributions associated with the explicit momentum and energy dependence of the proton self-energy, we find that the enhancement of the $\omega$-mass at high densities more than compensates for the substantial suppression of the $k$-mass. The resulting large effective mass is accompanied by a significant depletion of the proton quasiparticle strength. Finite temperatures strongly suppress this enhancement, primarily through modifications of the $\omega$-mass, while the $k$-mass exhibits a comparatively weak temperature dependence.

The imaginary part of the proton self-energy exhibits a more complicated dependence on three-nucleon forces. At intermediate densities and low proton momenta, destructive interference between the free-space two-nucleon interaction and the density-dependent effective interaction generated by three-nucleon forces reduces the quasiparticle damping. At higher densities and momenta, however, three-nucleon forces can substantially enhance the absorptive strength of the proton self-energy. The resulting proton spectral functions exhibit considerable broadening with increasing neutron density, while thermal broadening is most pronounced for low-momentum protons, where Pauli blocking severely restricts the available scattering phase space at low temperatures.

Finally, we have investigated the connection between the proton polaron energy and the density dependence of the nuclear symmetry energy. Within the parabolic approximation, we obtain symmetry energies of approximately 35 and 50 MeV at $n_0$ and $2n_0$, respectively, in overall good agreement with existing empirical constraints. Despite the strong sensitivity of the proton polaron energy to three-nucleon forces, the extracted symmetry energy exhibits very little dependence on their inclusion. This result reflects a substantial cancellation between three-body contributions to the neutron and proton chemical potentials in the limit of pure neutron matter.

The present study provides a microscopic framework for investigating the properties of baryonic impurities in neutron-rich matter under conditions relevant to neutron stars, core-collapse supernovae, and neutron star mergers. Future work will address the theoretical uncertainties associated with the choice of chiral nuclear interaction and the truncation of the many-body perturbation series, particularly at supranuclear densities. Extensions of the present framework to finite proton fractions \cite{finite} and hyperonic impurities would also be of considerable interest for understanding the composition, transport properties, and thermal evolution of neutron stars.

An interesting question concerns the possible competition between a delocalized proton polaron and a spatially localized proton accompanied by a distortion of the surrounding neutron density \cite{kw,loc}. In particular, the increase in the proton polaron energy with density at suprasaturation densities induced by three-nucleon forces suggests that a local depletion of the neutron density could become energetically favorable for the proton. Whether the resulting energy gain is sufficient to overcome the kinetic energy cost of proton localization and the energy cost of rearranging the neutron medium remains an open question. The microscopic polaron energies and effective masses obtained in the present work could provide useful input for future investigations of this phenomenon within an extended Thomas–Fermi framework \cite{loc}, similar to that employed in studies of inhomogeneous nuclear matter in neutron star crusts \cite{Lim17}. Complementary nonperturbative investigations based on impurity lattice Monte Carlo methods \cite{Frame20,Bour15} could provide direct insight into the spatial correlations between the proton impurity and the surrounding neutron medium.

\begin{acknowledgments}
We dedicate this work to the memory of Mannque Rho, whose pioneering contributions to our understanding of strong interactions and dense nuclear matter have inspired generations of nuclear physicists.

D.F.\ acknowledges partial support from the WoodNext Foundation through the Cyclotron Institute Research Cluster on Nuclear Astrophysics (CIRCoNA). J.W.H.\ was supported in part by the National Science Foundation under Grant No.\ PHY-2514930.
Y.L.\ was supported by the National
Research Foundation of Korea (NRF) grant funded by the Korea government (MSIT) (No.\ RS-2024-00457037) and
by Global - Learning \& Academic research institution for Master's·PhD students, 
and Postdocs (LAMP) Program of the National Research Foundation of Korea (NRF) grant funded by the Ministry of Education (No.\ RS-2024-00442483).
\end{acknowledgments}

\bibliography{References}

\end{document}